\documentclass[5p]{elsarticle}

\usepackage[normalem]{ulem}
\usepackage{bm}
\usepackage[utf8]{inputenc}
\usepackage{amsmath}
\usepackage{amssymb}
\usepackage{amsfonts}

\usepackage[labelfont=bf,labelsep=period]{caption}

\usepackage{graphicx}
\usepackage[dvipsnames]{xcolor}
\usepackage{yfonts}
\usepackage{siunitx}
\usepackage{enumitem}

\usepackage{epsfig}
\usepackage[colorlinks]{hyperref}
\usepackage{xspace}

\usepackage{tikz}
\usetikzlibrary{tikzmark}
\usetikzlibrary{positioning}

\definecolor{lime}{HTML}{A6CE39}
\DeclareRobustCommand{\orcidicon}{\hspace{-1mm}
	\begin{tikzpicture}
	\draw[lime, fill=lime] (0,0) 
	circle [radius=0.16] 
	node[white] {\sffamily\tiny\,ID};
	\draw[white, fill=white] (-0.0525,0.095) 
	circle [radius=0.007];
	\end{tikzpicture}
	\hspace{-3mm}
}

\foreach \x in {A, ..., Z}{\expandafter\xdef\csname orcid\x\endcsname{\noexpand\href{https://orcid.org/\csname orcidauthor\x\endcsname}
			{\noexpand\orcidicon}}
}

\hypersetup{linkcolor=BrickRed,citecolor=Green,
filecolor=Mulberry,
urlcolor=NavyBlue,
menucolor=BrickRed,
runcolor=Mulberry
}

\makeatletter
\newcommand{\abs}{\@ifstar\abssmall\absbig}
\newcommand{\absbig}[1]{\left \lvert #1 \right \rvert}
\newcommand{\abssmall}[1]{\lvert #1 \rvert}
\makeatother

\newcommand{\vrho}{\varrho}
\newcommand{\bvrho}{\bar{\varrho}}

\newcommand{\Neff}{N_{\mathrm{eff}}}

\newcommand{\dd}{\mathrm{d}}

\newcommand{\com}[1]{}
\newcommand{\ii}{\mathrm{i}}
\newcommand{\Tcm}{T_{\mathrm{cm}}}

\renewcommand{\H}{\mathcal{H}}

\newcommand{\J}{\mathcal{J}^\nu}
\newcommand{\V}{\mathcal{V}}
\renewcommand{\L}{\mathcal{J}^\ell}

\newcommand{\ATAOV}{{ATAO}-$\mathcal{V}\,$}
\newcommand{\ATAOJLV}{{ATAO}-$(\mathcal{J}^\nu\!+\!\mathcal{J}^\ell\! \pm \! \mathcal{V})\,$}

\newcommand{\nevo}{\texttt{NEVO}\xspace}

\makeatletter
\newcommand{\eadname}[1]{\@eadauthor={#1}}
\makeatother

\biboptions{sort&compress}

\journal{Physics Letters B}

\begin{document}

\begin{frontmatter}

\title{Charged-lepton asymmetries reshape neutrino flavor evolution in the early Universe}

\author[ific]{Julien Froustey\texorpdfstring{\protect\orcidJ{}}{}}
\eadname{Julien Froustey}
\ead{julien.froustey@ific.uv.es}
\author[iap]{Cyril Pitrou\texorpdfstring{\protect\orcidC{}}{}}
\eadname{Cyril Pitrou}
\ead{pitrou@iap.fr}

\affiliation[ific]{organization={Institut de Física Corpuscular (IFIC), CSIC-Universitat de València},
            addressline={Parc Científic UV, C/ Catedrático José Beltrán 2},
            postcode={E-46980},
            city={Paterna (València)},
            country={Spain}}
\affiliation[iap]{organization={Institut d'Astrophysique de Paris, CNRS UMR 7095, Sorbonne Université},
            addressline={98 bis Bd Arago},
            postcode={75014},
            city={Paris},
            country={France}}

\begin{abstract}
Primordial lepton asymmetries, possibly orders of magnitude larger than the baryon asymmetry, are key properties of particle physics in the early Universe. However, connecting them to cosmological observables, such as light-element abundances or cosmic microwave background anisotropies, requires an accurate treatment of their redistribution by neutrino oscillations prior to big-bang nucleosynthesis. We show that this evolution is dramatically altered when one includes the effect of charged-lepton asymmetries, which were prematurely neglected in previous studies. Indeed, even if small, they have a mean-field contribution to neutrino oscillations that strongly delays and eventually alters flavor conversions in the MeV era. We introduce a consistent, multi-momentum treatment of lepton asymmetries throughout this epoch, obtaining new preferred directions in the parameter space of flavor-dependent asymmetries.
\end{abstract}


\end{frontmatter}

\section{Introduction}
\label{sec:intro}

Observations of the anisotropies of the cosmic microwave background (CMB) and primordial abundances from big-bang nucleosynthesis (BBN) have yielded a precision measurement of the baryon asymmetry of the Universe $(n_B - n_{\bar{B}})/n_\gamma \sim 6 \times 10^{-10}$~\cite{Planck:2018vyg,AtacamaCosmologyTelescope:2025blo,SPT-3G:2025bzu}, and explaining this extremely small value remains a challenge to this day. Electric charge neutrality ties the net charged-lepton asymmetry to the baryon one, and it is commonly assumed that the lepton asymmetry must then reside in \emph{neutrino} flavor asymmetries, which can be orders of magnitude larger. A large lepton number can enable the resonant production of keV-scale sterile neutrino dark matter (Shi--Fuller mechanism) \cite{Shi:1998km,Abazajian:2001nj,Kishimoto:2008ic,Laine:2008pg,Ghiglieri:2015jua,Venumadhav:2015pla,Gorbunov:2025nqs,Vogel:2025aut,Akita:2025txo}, or, on the contrary, prevent the thermalization of light sterile neutrinos~\cite{Foot:1995bm,Chu:2006ua,Hannestad:2012ky,Mirizzi:2012we,Saviano:2013ktj}; it also affects the thermal history of the early Universe with possible observable signatures~\cite{Schwarz:2009ii,Wygas:2018otj,Gao:2021nwz,Bodeker:2020stj,Gonin:2026tyu}. Neutrino asymmetries are constrained through their effects on the expansion rate of the Universe, or equivalently the effective number of relativistic species $\Neff$ (an effect quadratic in the asymmetries of all flavors), and most directly by the action of the $\nu_e/\bar{\nu}_e$ asymmetry on the neutron-to-proton ratio at BBN~\cite{Lattanzi:2024hnq}. Indeed, the weak reactions $n + \nu_e \leftrightarrow p + e^-$, $n + e^+ \leftrightarrow p + \bar{\nu}_e$ and $n \leftrightarrow p + e^- + \bar{\nu}_e$ are shifted by electron (anti)neutrino distributions, resulting in more or fewer neutrons available for BBN, and modified primordial abundances.

BBN observations are compatible with a \emph{vanishing electron neutrino asymmetry}, with the reduced chemical potential $\xi_{\nu_e}^\mathrm{(BBN)} = (\mu_{\nu_e}/T)^\mathrm{(BBN)}$ constrained at the $10^{-2}$ level~\cite{Pitrou:2018cgg,Escudero:2022okz}. However, connecting the BBN-epoch degeneracy to the primordial one, set at much higher temperatures, requires an accurate treatment of the temperature range between 20 MeV and 0.01 MeV, during which collective neutrino oscillations redistribute the individual flavor asymmetries~\cite{Savage:1990by,Samuel:1995ri,Pastor:2001iu,Wong:2002fa,Abazajian:2002qx,Dolgov:2002ab,Pastor:2008ti,Gava:2010kz,Mangano:2010ei,Mangano:2011ip,Castorina:2012md,Johns:2016enc,Barenboim:2016shh}. In~\cite{Froustey:2021azz}, we performed the first calculation of three-flavor neutrino asymmetry evolution that included the full structure of the collision term. This allowed us to show in~\cite{Froustey:2024mgf} that large individual flavor asymmetries, almost of order unity, were allowed by current cosmological constraints in some directions of the parameter space. Subsequently, Domcke \emph{et al.} developed a momentum-averaged approach to solve the same evolution equations, allowing for a faster, yet accurate, scan of initial asymmetries. They identified the directions evading BBN constraints in the case of a zero total lepton asymmetry~\cite{Domcke:2025lzg}, and set a limit on the total lepton number in the early Universe~\cite{Domcke:2025jiy}.

Almost all previous studies\footnote{While this work was being completed, Ref.~\cite{tran2026muonmatterpotentialtightens} appeared, which also identifies the matter potential of residual muons as the cause of a delayed flavor conversion around 5 MeV, and notably derives tighter BBN bounds along the direction $L_\mu = - L_\tau$ (with $L_e = 0$). Our conclusions are in very good agreement.} of neutrino oscillations in the MeV era, including ours, make a simplifying assumption that seems justified at first glance: since at $20 \, \mathrm{MeV}$ the muon density is exponentially suppressed, the only charged particles left are $e^\pm$ and baryons, which sets the charged-lepton asymmetry (CLA) at the same level as the baryon asymmetry, rendering it negligible. As a consequence, the lepton number of a given flavor is assumed to reside entirely in the neutrino sector at the beginning of those calculations. However, this is incorrect, and lepton number is still transferred from the charged to the neutral leptons between 20 MeV and 10 MeV (see, e.g.,~\cite{Schwarz:2009ii,Venumadhav:2015pla,Akita:2025txo}). Indeed, the muon population is not completely negligible at this stage, such that the individual CLAs are nonzero, but are tightly constrained by $(n_{e^-} - n_{e^+}) \simeq - (n_{\mu^-} - n_{\mu^+})$ and they both decrease exponentially. This would be of little consequence if not for the fact that CLAs enter the mean-field potential that affects neutrino evolution. In the usual picture where CLAs are neglected, collective neutrino oscillations take place when the vacuum energy overcomes the thermal matter potential, which occurs around 12 MeV in the $\mu$-$\tau$ sector and around 5 MeV in the other sectors~\cite{Froustey:2021azz}. But this thermal potential, proportional to the sum of the energy density and pressure of $\mu^\pm$, is suppressed with respect to the usually neglected asymmetry potential by a factor $\sim 2 \langle E \rangle m_\mu/m_W^2 |\xi_\mu|^{-1} \sim 10^{-6} |\xi_\mu|^{-1}$, with $\langle E \rangle$ the average neutrino energy, $m_\mu$ and $m_W$ the muon and $W$ boson masses, and $\xi_\mu$ the muon reduced chemical potential. In this paper, we show that \emph{the asymmetric potential due to CLAs actually dominates in the $\mu$-$\tau$ sector, preventing flavor conversion until $\sim 5 \, \mathrm{MeV}$}. This results in a very different evolution of asymmetries, such that the previously established numerical connection between primordial and BBN-epoch asymmetries is upended.

We present our framework, including the treatment of CLAs and of the initial chemical equilibrium, in Sec.~\ref{sec:methods}. The delayed flavor transformation is discussed in Sec.~\ref{sec:delay}, and its consequences on the constraints on primordial lepton asymmetries in Sec.~\ref{sec:constraints}. We assess the numerical accuracy of our results in Sec.~\ref{sec:accuracy}, before concluding in Sec.~\ref{sec:conclusion}.

\section{Framework}
\label{sec:methods}

\subsection{Quantum kinetic equations}
\label{subsec:QKE}

We define the comoving asymmetry of a species $i$ as $\eta_i \equiv (n_i - n_{\bar{\imath}})/\Tcm^3$, where $n_{i,\bar{\imath}}$ are the number densities and $\Tcm$ is the comoving temperature, which is proportional to $a^{-1}$ (inverse of the scale factor) and normalized to be the temperature of the Universe after $\mu^\pm$ annihilations, but before $e^\pm$ annihilations. We make this choice of normalization to connect with previous work (which mostly neglected the muon's contribution), and because this ensures that the neutrino temperature through most of a run is close to $\Tcm$. The \emph{lepton number} in a given flavor is defined here as $L_\alpha = \eta_{\alpha^-} + \eta_{\nu_\alpha}$. Each $L_\alpha$ is a conserved quantity until neutrino oscillations set in.
%
%

We describe the evolution of neutrino distributions, the plasma temperature and the CLAs by updating the code \nevo developed in~\cite{Froustey:2020mcq,Froustey:2021azz,Froustey:2022sla}. The (anti)neutrino ensemble is described by one-body density matrices $\vrho$ ($\bvrho$), which generalize the classical distributions to account for flavor mixing. In particular, the number densities read $n_{\nu_\alpha} = \Tcm^3 \int_{y}{\varrho_{\alpha \alpha}(x,y)}$, introducing the dimensionless quantities $x = m_e/\Tcm$ and $y = p/\Tcm$ (with $p$ the spatial momentum), and the shorthand notation $\int_y = \int_{0}^{\infty}{y^2 \dd{y}/(2 \pi^2)}$. The evolution of the density matrices is given by the Quantum Kinetic Equations (QKEs)~\cite{Sigl:1993ctk,Volpe:2013uxl,Blaschke:2016xxt,Froustey:2020mcq,Froustey:2021azz,Froustey:2022sla}
\begin{subequations}
\begin{align}
    \frac{\partial \vrho(x,y)}{\partial x} &= - \ii \left[\J + \L + \V , \vrho \right] + \mathcal{K} \, , \label{eq:QKE_rho} \\
    \frac{\partial \bvrho(x,y)}{\partial x} &= - \ii \left[\J + \L - \V, \bvrho \right] + \overline{\mathcal{K}} \, . \label{eq:QKE_rhobar}
\end{align}
\end{subequations}
We specify hereafter the different right-hand side contributions. As in~\cite{Froustey:2021azz,Froustey:2024mgf}, we denote by $\mathcal{V} \equiv \H_0 + \H^\ell_\mathrm{s}$ the sum of the vacuum Hamiltonian and symmetric matter mean-field potential. Specifically,
\begin{equation}
    \H_0(x,y) = \frac{1}{xH} \frac{1}{\Tcm} \times U \frac{\mathbb{M}^2}{2y} U^\dagger \, ,
\end{equation}
with $H$ the expansion rate, $\mathbb{M}^2 = \mathrm{diag}(0,\Delta m^2_{21},\Delta m^2_{31})$ the matrix of mass-squared differences, and $U$ the Pontecorvo--Maki--Nakagawa--Sakata matrix. We take the mixing parameter values from~\cite{ParticleDataGroup:2026mpi}, and set the CP phase to zero. We note that the argument developed in~\cite{Froustey:2021azz}, justifying that the results were independent of $\delta_\mathrm{CP}$, no longer applies since, as we show below, there is no separation between the $\mu$-$\tau$ flavor conversion and the $e$-flavor ones. Nevertheless, the uncertainty associated with $\delta_\mathrm{CP}$ and the mixing angles is discussed in Sec.~\ref{sec:accuracy}, and it does not affect our conclusions. The symmetric thermal matter potential is
\begin{equation}
\label{eq:H_matter}
    \H^\ell_\mathrm{s}(x,y) = - \frac{1}{xH} \Tcm^5 \times  \frac{2 \sqrt{2} G_F y}{m_W^2} \times \mathrm{diag}\left(\hat{\rho}_{\alpha^\pm} + \hat{P}_{\alpha^\pm}\right) \, ,
\end{equation}
with $\hat{\rho}_{\alpha^\pm} = (\rho_{\alpha^-} + \rho_{\alpha^+})/\Tcm^4$ the dimensionless energy density, and likewise for the pressure $\hat{P}$. The self-interaction mean field $\J$ is proportional to the neutrino asymmetry matrix
\begin{equation}
    \J(x) = \frac{1}{xH} \Tcm^3 \times \sqrt{2} G_F \int_{y}{(\vrho - \bvrho)} \, .
\end{equation}
The new term that was neglected in previous studies and that is the driver of the changes discussed in this work is the asymmetric matter mean-field potential,
\begin{equation}
    \L(x) = \frac{1}{xH} \Tcm^3 \times \sqrt{2} G_F \times \mathrm{diag}\left(\eta_{\alpha^-} \right) \, .
\end{equation}
This is the standard Mikheyev–Smirnov–Wolfenstein (MSW) potential that is considered in astrophysical settings. In the standard cosmological scenario with no asymmetry, it vanishes and one needs to go to next-to-leading order beyond Fermi theory to obtain the symmetric potential~\eqref{eq:H_matter}~\cite{Notzold:1987ik,Sigl:1993ctk}. This is why $\H^\ell_\mathrm{s}$ is suppressed with respect to $\L$ (see the $1/m_W^{2}$ factor). Since the exponential decrease of the muon population is the same in $\L_{\mu \mu}$ and $(\H^\ell_\mathrm{s})_{\mu \mu}$, this allows even small remaining CLAs to largely affect the evolution.

Finally, the collision terms $\mathcal{K}$, $\overline{\mathcal{K}}$ account for scattering with charged leptons, scattering between (anti)neutrinos, and pair creation/annihilation reactions. Compared with previous work, we now include all reactions with muons and antimuons (see Sec.~\ref{subsec:CLA} for the new processes).

\subsection{Evolution of charged-lepton asymmetries}
\label{subsec:CLA}

We also need to evolve the muon asymmetry (which, by charge neutrality,\footnote{We neglect the baryon contribution to charge neutrality, which would modify CLAs at the percent level at the transition.} is the opposite of the electron one, $\eta_{\mu^-} = - \eta_{e^-}$). We have
\begin{equation}
  \frac{\mathrm{d}\eta_{\mu^-}}{\mathrm{d}x}  = -\int_{y}    \Big[\mathcal{K}^{\rm CC}(y)-\overline{\mathcal{K}}^{\rm CC}(y)\Big]_{\mu\mu}\,,
  \label{eq:deta_mu}
\end{equation}
where $\mathcal{K}^\mathrm{CC}$ is the flavor-changing charged-current part of the neutrino collision term, i.e., the contribution of the processes $\nu_\alpha + \ell_\beta^- \leftrightarrow \nu_\beta + \ell_\alpha^-$ with $\alpha \neq \beta$, and of those related by crossing symmetry. Since a $W$ vertex couples $\ell_\alpha$ to $\nu_\alpha$ only, these processes conserve each lepton flavor number, so that $\left.\Delta \eta_{\mu^-}\right\rvert_\mathrm{CC} = - \left.\Delta \eta_{\nu_\mu}\right\rvert_\mathrm{CC}$, which gives Eq.~\eqref{eq:deta_mu}. They also conserve electric charge, $\left.\Delta \eta_{e^-}\right\rvert_\mathrm{CC} = - \left.\Delta \eta_{\mu^-}\right\rvert_\mathrm{CC}$, so that the relation $\eta_{e^-} = -\eta_{\mu^-}$ is preserved during the evolution. The muon distribution is a Fermi--Dirac one, with a chemical potential $\mu_{\mu^-}$ obtained by inverting the relation $\eta_{\mu^-}(\mu_{\mu^-})$. The same thing is done for electrons (with $\eta_{e^-} = - \eta_{\mu^-}$).

For completeness, we list the flavor-changing charged-current processes that are now included in \nevo:
\begin{equation}
\label{eq:FCCC}
\begin{aligned}
    \nu_e + \mu^- &\longleftrightarrow \nu_\mu + e^- \, ,  \\
    \nu_e + e^+ &\longleftrightarrow \nu_\mu + \mu^+ \, ,  \\
    \nu_e + \bar{\nu}_\mu &\longleftrightarrow e^- + \mu^+ \, ,  \\
    \mu^- &\longleftrightarrow e^- + \bar{\nu}_e + \nu_\mu \, ,
\end{aligned}
\end{equation}
along with their CP-conjugates (e.g., $\bar{\nu}_e + \mu^+ \leftrightarrow \bar{\nu}_\mu + e^+$). 

\subsection{Initial conditions: chemical equilibrium}
\label{subsec:equilibrium}

At high temperatures, all species are in thermal and chemical equilibrium (temperature $T$, chemical potential $\mu_i$). This equilibrium is completely determined by a set of conserved quantities.

Specifically, for temperatures around 20 MeV, we want to determine the values of $\{\mu_{e^-},\mu_{\mu^-},\mu_{\nu_e},\mu_{\nu_\mu},\mu_{\nu_\tau}\}$. Each antiparticle has $\mu_{\bar{\imath}} = - \mu_i$, as a consequence of the reactions $\ell_\alpha^- + \ell_\alpha^+ \leftrightarrow 2 \gamma$ for charged leptons, and $\nu_\alpha + \bar{\nu}_\alpha \leftrightarrow e^- + e^+$ for neutrinos. We have five equations relating the five unknowns: \emph{(i)--(iii)} the conservation of each flavor lepton number $L_\alpha = \eta_{\alpha^-} + \eta_{\nu_\alpha}$; \emph{(iv)} the equilibrium of the reactions~\eqref{eq:FCCC}, which enforce $\mu_{e^-} - \mu_{\mu^-} = \mu_{\nu_e} - \mu_{\nu_\mu}$; and \emph{(v)} charge neutrality (neglecting the subdominant baryons), such that $\eta_{e^-} = - \eta_{\mu^-}$. Note that the relations $\eta_i(\mu_i)$ are given by standard thermodynamic integrals.

\begin{figure}[!t]
    \centering
    \includegraphics[width=0.93\columnwidth]{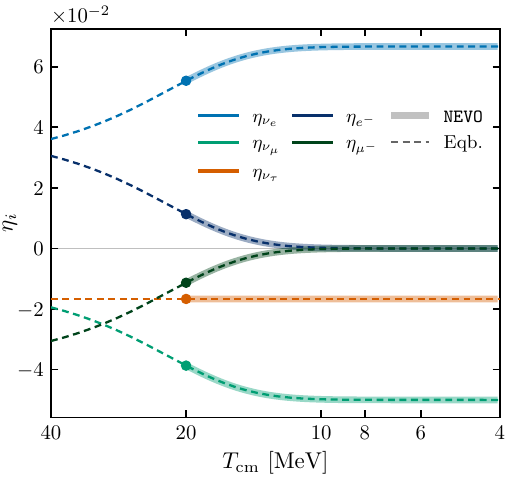}
    \caption{Evolution of individual asymmetries at equilibrium versus the \nevo calculation below 20 MeV, for the initial lepton numbers $(6 L_e, 6L_\mu, 6 L_\tau) = (0.4,-0.3,-0.1)$, also used in Fig.~\ref{fig:evolution_example}.}
    \label{fig:test_eqb}
\end{figure}

To check our implementation of the new flavor-changing charged-current reactions and their associated equilibrium in \nevo, we compare, in Fig.~\ref{fig:test_eqb}, the evolution of asymmetries for the initial configuration $(6 L_e, 6L_\mu, 6 L_\tau) = (0.4,$ $-0.3, -0.1)$ as given by the equilibrium dictated by the above conditions (dashed lines), and as obtained from a \nevo run started at 20 MeV on the equilibrium state, but without flavor oscillations (thick lines). The dark blue and dark green curves correspond to CLAs, which cancel (up to the neglected baryon contribution) but are individually large enough to drive the effects discussed in Sec.~\ref{sec:delay}.

\subsection{Numerical implementation}
\label{subsec:numerics}

In this work, we use $N_y = 31$ linearly spaced momentum bins between $y_\mathrm{min} = 0.02$ and $y_\mathrm{max} = 23$. At $\Tcm = 20 \, \mathrm{MeV}$, we assume that all species are in the equilibrium described in Sec.~\ref{subsec:equilibrium}. We solve the QKEs using the \ATAOJLV approximation, where the density matrices are made diagonal in the same basis as the Hamiltonian, given the very large oscillation frequencies (see details in~\cite{Froustey:2020mcq,Froustey:2021azz,Froustey:2022sla}, the additional term $\L$ being included here). Below $\Tcm = 1.4 \, \mathrm{MeV}$, we switch to an \ATAOV scheme, as the asymmetric mean-field potentials do not drive the dynamics of the asymmetries anymore and can be discarded (see~\cite{Froustey:2024mgf} for details, and Sec.~\ref{sec:accuracy} for a convergence test).

\section{Asymmetry-induced delayed flavor transformation}
\label{sec:delay}

\begin{figure}[!t]
    \centering
    \includegraphics[width=0.95\columnwidth]{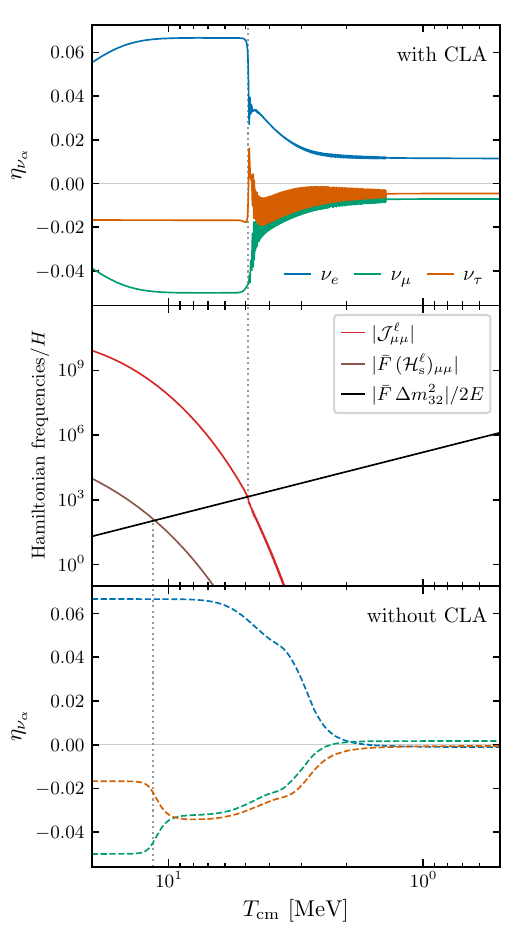}
    \caption{Evolution of neutrino asymmetries when including (top) or neglecting (bottom) charged-lepton asymmetries. The middle panel displays the different contributions to the asymmetry evolution equation in the $\mu$-$\tau$ sector, showing the delayed matter-to-vacuum MSW transition when CLAs are included.}
    \label{fig:evolution_example}
\end{figure}

We show in Fig.~\ref{fig:evolution_example} the evolution of asymmetries for the same initial configuration as Fig.~\ref{fig:test_eqb}, assuming a normal ordering of neutrino masses. When including CLAs, we see how each lepton number gets transferred into the neutrino sector above 10 MeV — an evolution identical to that of Fig.~\ref{fig:test_eqb} — before flavor conversion occurs around 5 MeV. When neglecting CLAs, i.e., using the exact same assumptions as in~\cite{Froustey:2024mgf}, the evolution is very different: neutrino asymmetries are initially constant (since all the lepton number is in this sector by construction), and a first conversion in the $\mu$-$\tau$ sector starts around 12 MeV. This ultimately leads to vastly different asymmetries, showing how critical the inclusion of CLAs is.

We emphasize that the starting state in the bottom panel is not physical: at this temperature, the reactions $\nu_e + \mu^- \leftrightarrow \nu_\mu + e^-$ enforce the relation $\mu_{\nu_e} - \mu_{\nu_{\mu}} = \mu_{e^-} - \mu_{\mu^-}$, which, along with electric neutrality, corresponds to the initial conditions seen in the top panel (see Sec.~\ref{subsec:equilibrium}).

One can understand how flavor transformation is delayed by CLAs (here, from 12 MeV to 5 MeV) by focusing on the $\mu$-$\tau$ sector, so that all matrices are $2 \times 2$ in flavor space. One can then write the evolution of the asymmetry $\mathcal{A} = \int_{y}{(\vrho - \bvrho)}$ (see details in~\cite{Froustey:2021azz})
\begin{equation}
\label{eq:dA_dx}
    \frac{\dd \mathcal{A}}{\dd x} \simeq - \ii \left[\bar{F} \, \mathcal{V}_{\langle y \rangle}, \mathcal{A}\right] - \ii \left[\L,\mathcal{A}\right] + \int_{y}{(\mathcal{K} - \overline{\mathcal{K}})} \, ,
\end{equation}
where $\bar{F} \propto (\eta_{\nu_\mu} + \eta_{\nu_\tau})$ (for small asymmetries) is a ``slowness factor''~\cite{Wong:2002fa,Abazajian:2002qx,Froustey:2021azz}, and $\V_{\langle y \rangle}$ is $\mathcal{V}$ calculated at an average momentum $\langle y \rangle \simeq 3.15$. The self-interaction term does not appear in Eq.~\eqref{eq:dA_dx} since $\J \propto \mathcal{A}$ commutes with $\mathcal{A}$. Before flavor conversion, the matter potentials are flavor-diagonal and $\J+\L \propto \mathrm{diag}(L_\alpha)$ is fixed by the conserved lepton numbers, with or without CLAs. Including CLAs therefore does not change the total asymmetric potential, but transfers part of it from $\J$, which follows $\mathcal{A}$ and does not hinder its synchronous oscillations, to $\L$, which acts as a fixed flavor-diagonal MSW potential. Unlike the vacuum term, it is not reduced by the slowness factor $\bar F$.

Specifically, synchronous oscillations start when $\mathcal{A}$ becomes non-diagonal in flavor space, which happens when the flavor-diagonal terms in the commutators on the right-hand side (i.e., $\L$ and $\bar{F} \H^\ell_\mathrm{s}$) are overcome by the vacuum term ($\bar{F} \H_0$). When ignoring CLAs, the $\L$ term is not present and the MSW-like transition occurs when $T_\mathrm{MSW}^6 \times 2 \sqrt{2} G_F \langle y \rangle (\hat{\rho}_{\mu^\pm} + \hat{P}_{\mu^\pm})/m_W^2 = |\Delta m^2_{32}|/2 \langle y \rangle$, which yields $T_\mathrm{MSW} \simeq 11.5 \, \mathrm{MeV}$ and corresponds to the intersection of the brown and black curves on the middle panel of Fig.~\ref{fig:evolution_example}. Conversely, when CLAs are included, one can see that the $\L$ potential actually dominates over the symmetric matter potential by several orders of magnitude, such that $\mathcal{A}$ is locked as flavor-diagonal until $T_\mathrm{MSW}^4 \times \sqrt{2} G_F |\eta_{\mu^-}| = |\bar{F} ||\Delta m^2_{32}|/2 \langle y \rangle$, yielding $T_\mathrm{MSW} \simeq 4.9 \, \mathrm{MeV}$. These estimates are in very good agreement with the numerical solution (see Fig.~\ref{fig:evolution_example}). 

We note that at 5 MeV, transitions involving the $e$ sector also take place. $\L$ also dominates the splittings involving $\nu_e$ above $\sim 5$ MeV, but since it decreases exponentially, it drops below the vacuum term at a temperature that nearly coincides with the usual electron-driven transition, which is therefore barely shifted. Including CLAs, all the multi-sector collective oscillations then occur almost simultaneously, resulting in a much more abrupt evolution. We have validated our numerical approach and the accuracy of the transition by directly solving the full QKEs in the temperature range $\Tcm \in [5.4 \, \mathrm{MeV}, 4.2 \, \mathrm{MeV}]$, which showed excellent agreement.

\section{Accurate constraints on primordial lepton asymmetries}
\label{sec:constraints}

\begin{figure*}[!t]
    \centering
    \includegraphics[width=0.9\textwidth]{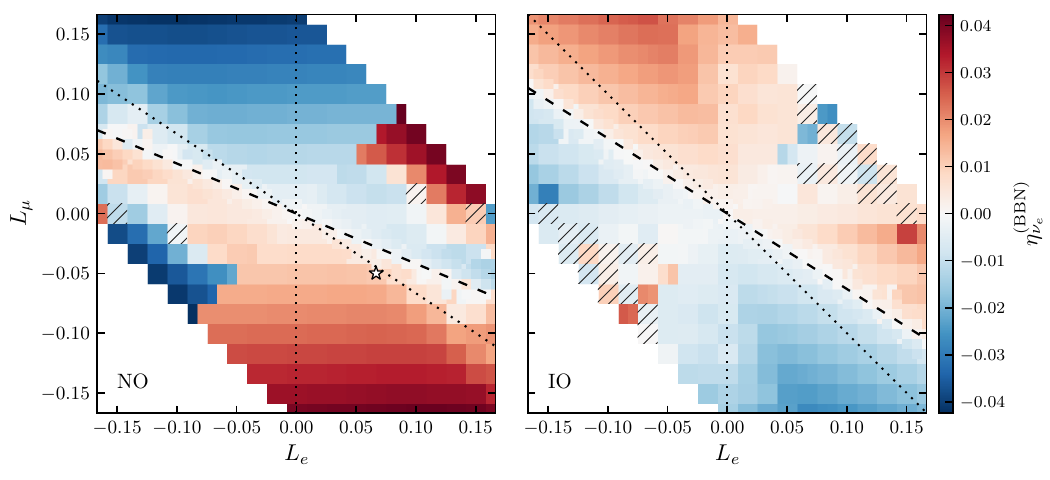}
    \caption{Final electron neutrino asymmetries in the plane of initial lepton numbers $(L_e, L_\mu)$ at 20 MeV, with $L_\tau = - L_e - L_\mu$. The dotted black lines are the directions of $\eta_{\nu_e}^{(\mathrm{BBN})} \simeq 0$ obtained in~\cite{Domcke:2025lzg}, while the dashed lines are the new directions [Eq.~\eqref{eq:zeroline}]. The starred point is shown in Fig.~\ref{fig:evolution_example}. Hatched points are numerically unreliable (see Sec.~\ref{sec:accuracy}).}
    \label{fig:planes_NO_IO}
\end{figure*}

The dramatic change seen in Fig.~\ref{fig:evolution_example} when CLAs are included is not specific to that point. In order to illustrate the consequences of this new physical ingredient on the constraints set on primordial lepton asymmetries, we focus here on the case of a zero total lepton number $L_e + L_\mu + L_\tau = 0$. We show in Fig.~\ref{fig:planes_NO_IO} the frozen-out electron neutrino asymmetries $\eta_{\nu_e}^{(\mathrm{BBN})} = \eta_{\nu_e}(\Tcm \ll m_e)$ for a grid of initial lepton number configurations in the plane $(L_e, L_\mu)$, with $L_\tau = - L_e - L_\mu$, for a normal ordering (NO, left) and an inverted ordering (IO, right) of neutrino masses. The momentum-averaged study of Ref.~\cite{Domcke:2025lzg}, which was in overall good agreement with our previous multi-momentum version of \nevo~\cite{Froustey:2024mgf}, identified regions of vanishing $\eta_{\nu_e}^{(\mathrm{BBN})}$ which are shown as black dotted lines in Fig.~\ref{fig:planes_NO_IO}.\footnote{\label{fn:typo} There is a typo in the abstract and conclusion of~\cite{Domcke:2025lzg}, which cite the direction $L_e \simeq - 2/3 \, L_\mu$, while it should read $L_\mu \simeq - 2/3 \, L_e$. We confirm this in Fig.~\ref{fig:planes_old_NO_IO}.} A vanishing $\eta_{\nu_e}^{(\mathrm{BBN})}$ is a proxy for regions of the parameter space which satisfy BBN constraints~\cite{Froustey:2024mgf}. Complete cosmological constraints, which require including sometimes discrepant $\Neff$ measurements~\cite{SPT-3G:2025bzu,Tristram:2025you} and distinguishing between different deuterium abundance predictions~\cite{Pitrou:2020etk,Pitrou:2021vqr,Launders:2026ciu}, are left for future work. We note that, in contrast to the standard determinations~\cite{Aver:2020fon,Aver:2026dxv}, lower measurements of the helium-4 primordial abundance reported by the EMPRESS collaboration could be explained by a nonzero $\eta_{\nu_e}^{(\mathrm{BBN})}$~\cite{Matsumoto:2022tlr,Yanagisawa:2025mgx,Burns:2022hkq,Escudero:2022okz,Froustey:2024mgf}. This does not qualitatively alter our conclusions, since the regions of fixed $\eta_{\nu_e}^{(\mathrm{BBN})}$ (not just the zero line) are substantially modified when CLAs are considered.

\subsection{Reference results without CLAs}
\label{subsec:noCLA}

\begin{figure*}[!t]
    \centering
    \includegraphics[width=0.9\textwidth]{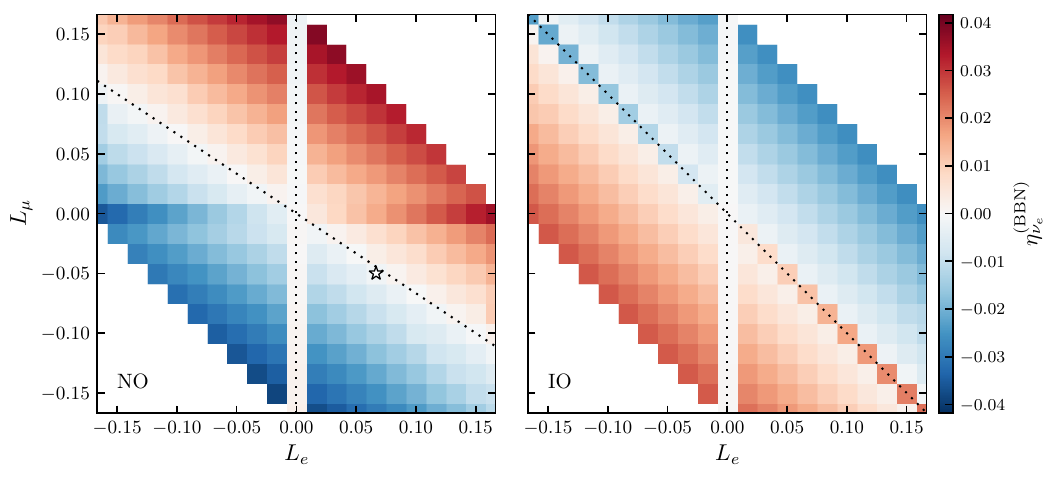}
    \caption{Same as Fig.~\ref{fig:planes_NO_IO}, but ignoring CLAs (i.e., matching the code used in~\cite{Froustey:2024mgf}). The dotted lines are again the preferred directions quoted in Ref.~\cite{Domcke:2025lzg}, and they agree with our results (see text for a discussion of the IO plane).}
    \label{fig:planes_old_NO_IO}
\end{figure*}

For clarity and to emphasize the agreement of our code with the analysis of Ref.~\cite{Domcke:2025lzg}, we show in Fig.~\ref{fig:planes_old_NO_IO} the same quantities as in Fig.~\ref{fig:planes_NO_IO}, but neglecting CLAs. This corresponds to using the equations and code of Ref.~\cite{Froustey:2024mgf}, albeit with updated mixing angles and mass-squared differences.

The lines of vanishing asymmetries in the NO case (left panel) agree very well with the directions $L_e \simeq 0$ and $L_\mu \simeq - 2/3 L_e$, matching~\cite{Domcke:2025lzg} up to a corrected typo (see footnote~\ref{fn:typo}). In the IO case, we also clearly see the line $L_e \simeq 0$. In addition, Domcke \emph{et al.} quote the line $L_\mu \simeq - L_e$. More specifically, we find that $\eta_{\nu_e}^\mathrm{(BBN)}$ is largely reduced on either side of that line, which agrees with Fig.~4 in~\cite{Domcke:2025lzg}.

\subsection{New preferred directions with CLAs}
\label{subsec:withCLA}

When CLAs are included, comparing Fig.~\ref{fig:planes_NO_IO} with Fig.~\ref{fig:planes_old_NO_IO}, we see that the sign of the final $\eta_{\nu_e}$ is reversed in a large part of the parameter space. For instance, in NO, the quadrant $(L_e > 0, L_\mu < 0)$ has mostly $\eta_{\nu_e}^\mathrm{(BBN)} \geq 0$ ($\leq 0$) with (without) CLAs. Regarding the zero lines, there are two qualitative differences: (i) the vertical lines for $L_e \simeq 0$ no longer lead to a vanishing $\eta_{\nu_e}^{(\mathrm{BBN})}$; and (ii) the oblique lines are tilted with respect to the no-CLA ones, such that the actual favored directions are
\begin{equation}
\label{eq:zeroline}
\begin{aligned}
    L_\mu \simeq - 0.42 \, L_e \, , \quad L_\tau \simeq -0.58 \, L_e && &\text{[NO]} \, , \\
    L_\mu \simeq - 0.62 \, L_e \, , \quad L_\tau \simeq -0.38 \, L_e && &\text{[IO]} \, .
\end{aligned}
\end{equation}
They are shown as dashed black lines in Fig.~\ref{fig:planes_NO_IO}.

With CLAs, the $L_e \simeq 0$ lines do not lead to a vanishing final $\eta_{\nu_e}$. This is because, without CLAs, $\eta_{\nu_e}$ only varies after the $\mu$-$\tau$ transition, even though that transition is delayed because of the special $\eta_{\nu_\mu} + \eta_{\nu_\tau} = 0$ configuration~\cite{Barenboim:2016shh,Froustey:2021azz}. The $\nu_\mu$ and $\nu_\tau$ asymmetries then oscillate around zero: $\eta_{\nu_e}$ is ``pulled'' in opposite directions as the temperature decreases, which results in a small $\eta_{\nu_e}^\mathrm{(BBN)}$. On the contrary, with CLAs, the $\mu$-$\tau$ transition is pushed down to the same temperature as (or even slightly below) the electron-driven ones. This results in a large $\nu_e$ conversion and thus a growth of $|\eta_{\nu_e}|$, hence the disappearance of the zero line.

\section{Numerical accuracy}
\label{sec:accuracy}

\begin{figure}[!t]
    \centering
    \includegraphics[width=0.96\columnwidth]{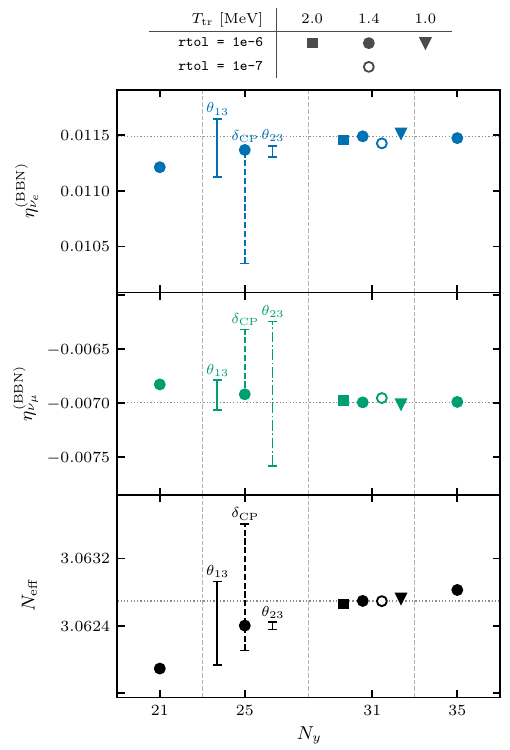}
    \caption{Final electron neutrino asymmetry (top), muon neutrino asymmetry (middle), and $\Neff$ (bottom), for calculations of the configuration of Fig.~\ref{fig:evolution_example} (including CLAs), varying some numerical parameters. The ``reference'' values correspond to the filled circles with 31 momentum bins, and are shown with a dotted horizontal line. The error bars show the variation incurred from the $\pm 1 \sigma$ uncertainty on the mixing angles~\cite{ParticleDataGroup:2026mpi}, and from $\delta_\mathrm{CP}$ in the $3\sigma$ range from~\cite{Esteban:2024eli,ParticleDataGroup:2026mpi}.}
    \label{fig:convergence}
\end{figure}

The precision of our results is affected by several numerical parameters. First, there is the tolerance of the differential equation solver used in \nevo, namely, the parameters \texttt{rtol} and \texttt{atol} in the function \texttt{solve\_ivp} from SciPy. We always set $\mathtt{atol} = 0.1 \times \mathtt{rtol}$, and by default $\mathtt{rtol} = 10^{-6}$. Second, we use a momentum grid of $N_y = 31$ bins, which is a compromise between accuracy and computational cost (which scales at least like $N_y^3$~\cite{Froustey:2020mcq}). Third, we switch our code from an adiabatic scheme using the full Hamiltonian [\ATAOJLV] to one that ignores the asymmetric potentials [\ATAOV] below a transition temperature $T_\mathrm{tr}=1.4 \, \mathrm{MeV}$. Finally, the mixing parameters are measured with some uncertainty~\cite{ParticleDataGroup:2026mpi}.

We show in Fig.~\ref{fig:convergence} the impact of varying the values of these different parameters on our results, for the same configuration as in Fig.~\ref{fig:evolution_example}. Concerning the mixing parameters, we ran the $N_y = 25$ case with each angle and mass-squared difference taking its $\pm 1 \sigma$ value from~\cite{ParticleDataGroup:2026mpi}. We only display the dominant sources of variation: $\theta_{13}$ (solid bar), which affects $\eta_{\nu_e}$ and $\Neff$, and $\theta_{23}$ (dash-dotted bar), which modifies the $\nu_\mu$-$\nu_\tau$ distribution (with little impact on the cosmological observables). The Dirac phase is poorly constrained and its likelihood is far from Gaussian; our reference value $\delta_\mathrm{CP} = 0$ lies at the edge of the NO $3\sigma$ range of the latest global analyses~\cite{Esteban:2024eli,ParticleDataGroup:2026mpi}. Rather than a $1\sigma$ uncertainty, we therefore show the full range of variation when $\delta_\mathrm{CP}$ spans this interval (dashed bar). The variations are all at the $10^{-3}$ level. We have checked that the zero lines in Fig.~\ref{fig:planes_NO_IO} are not modified (at our grid spacing in $L_\alpha$) when varying $\delta_\mathrm{CP}$, while some points away from the zero line show variations slightly below the $10^{-2}$ level. A dedicated study of the CP phase effects is outside the scope of this work, but will be particularly timely when this parameter is better constrained by future long-baseline oscillation experiments~\cite{DUNE:2020jqi,Hyper-Kamiokande:2025fci}.

From the observed variations, we can estimate that the absolute uncertainty on the final asymmetries and on $\Neff$ is at the $10^{-3}$ level near the zero line (which is our main result). We have checked on several other points, both in NO and IO, that these are indeed the typical uncertainties on our results due to the numerics of the code.

This is, however, not the case for some specific points where the asymmetry equilibration is particularly sensitive. We have run our grid of points with different solver tolerances and momentum grid sizes; if the sign of $\eta_{\nu_e}^\mathrm{(BBN)}$ varies from run to run, we flag this point and hatch it in Fig.~\ref{fig:planes_NO_IO}. The locations of these numerically unreliable points do not coincide with the zero lines, and therefore do not affect our main results. Ref.~\cite{tran2026muonmatterpotentialtightens} also identifies numerical instabilities for large lepton numbers.

\section{Conclusion}
\label{sec:conclusion}

We have shown that the redistribution of primordial asymmetries by neutrino oscillations before BBN is dramatically affected by the commonly neglected charged-lepton asymmetries. For instance, for the configuration of Fig.~\ref{fig:evolution_example}, the $\nu_\mu$-$\nu_\tau$ conversion which was thought to take place at $\sim 12 \, \mathrm{MeV}$ is prevented until $\sim 5 \, \mathrm{MeV}$ by the mean-field potential due to CLAs.

This physics, which has been unduly neglected in the literature, leads to qualitative and quantitative differences in the landscape of allowed primordial asymmetries. We have focused on the case of zero total lepton number, and have shown that the conclusions of Ref.~\cite{Domcke:2025lzg} must be amended, see Eq.~\eqref{eq:zeroline}.

There are still regions of the parameter space with relatively large asymmetries which evade BBN constraints, but they cannot be accurately determined without accounting for CLAs. Future work will be devoted to exploring situations with a nonzero total lepton number (as in, e.g.,~\cite{Froustey:2024mgf,Domcke:2025jiy}, which ignored CLAs) and obtaining complete cosmological constraints which combine BBN and CMB data.

\section*{Acknowledgments}

We thank K. Akita, G. Fuller, M. Gonin, M. Ovchynnikov and S. Pastor for useful discussions. J.F. is supported by the Severo Ochoa Excellence Grant CEX2023-001292-S funded by MICIU/AEI/10.13039/501100011033. We acknowledge the use of Claude Opus 5.5 (Anthropic) for code development and draft revision. All results are the responsibility of the authors.

\bibliographystyle{bibi}
\bibliography{biblio}

\end{document}